\documentclass[trackchanges,twocolumn]{aastex701}
\usepackage{CJK}

\newcommand{\msun}{{\rm M}_\odot}
\newcommand{\rsun}{{\rm R}_\odot}
\newcommand{\fdir}{./}

\begin{document}
\begin{CJK*}{UTF8}{gbsn}

\title{Tertiary stars of dormant black hole binaries discovered by
  Gaia}

\author[orcid=0000-0002-8461-5517,sname='Tanikawa']{Ataru Tanikawa}
\affiliation{Center for Information Science, Fukui Prefectural University}
\email[show]{tanik@g.fpu.ac.jp}

\author[orcid=0000-0003-1579-5937,sname='Tokuno']{Takato Tokuno}
\affiliation{Department of Earth and Space Science, The University of Osaka}
\email{}


\begin{abstract}

  The Gaia mission and its follow-up observations have discovered $26$
  dormant black holes (BHs) in binary systems, also known as ``Gaia
  BHs''. Gaia BHs may form via dynamical capture in star clusters
  and host bound tertiary stars. We search for tertiary companions
  gravitationally bound to Gaia BHs and find a promising tertiary
  candidate around Gaia BH7 with a Gaia source ID of
  1107730515848486016. Although Gaia BH14 is less likely than Gaia
  BH7 to have a tertiary star, we retain it in our candidate list. We
  compare these candidates with tertiary companions in simulated Gaia
  BH-like binaries and find that their properties are broadly
  consistent, although the observed fraction of Gaia BHs with
  tertiary stars ($5$ -- $10$ \%) is slightly lower than that in our
  simulations ($10$ -- $20$ \%). This supports the formation of Gaia
  BHs within star clusters. This argument will become more robust
  with Gaia DR5 or astrometric observations from other facilities, as
  astrometric precision improves with a longer baseline.

\end{abstract}



\section{Introduction}
\label{sec:Introduction}

The Gaia mission has revealed a new population of black holes (BHs),
also known as ``Gaia BHs'' \citep{2023MNRAS.518.1057E,
  2023MNRAS.521.4323E, 2023ApJ...946...79T, 2024A&A...686L...2G,
  2026arXiv261204279G, 2026arXiv261213669J}. Aside from Gaia BH10,
Gaia BHs are dormant or exhibit only faint X-ray and radio emission,
because they undergo little mass accretion owing to the wide
separations from their companions \citep[but see][]{2026arXiv261218671M}. Some Gaia BHs
have orbital periods of $100$ -- $1000$ days and are difficult to form
through standard binary evolution models \citep[but
  see][]{2024MNRAS.535L..44G, 2024MNRAS.535.3577K,
  2024A&A...692A.141K, 2026A&A...713A..58M}. Alternatively, they may
form via dynamical capture in star clusters
\citep{2023MNRAS.526..740R, 2024MNRAS.527.4031T, 2024OJAp....7E..39T,
  2024ApJ...965...22D, 2024A&A...688L...2M, 2025MNRAS.538..243F}. By
contrast, Gaia BHs with orbital periods of $\gtrsim 4000$ days, such
as Gaia BH3, can form through isolated binary evolution
\citep{2024OJAp....7E..38E, 2024A&A...690A.144I}.

If some Gaia BHs form in star clusters, they can be accompanied by
tertiary stars \citep{2024MNRAS.527.4031T}. Such hierarchical triple
systems can form when Gaia BHs act as single stars and dynamically
capture other stars. In these systems, the separations between the
tertiary stars and the Gaia BHs tend to be wide due to the presence of
the inner Gaia BH binaries. This mechanism is analogous to the
previously proposed formation process for wide binaries in star
clusters \citep{2010MNRAS.404.1835K, 2026ApJ..1001L..33B}. Because
the separation between a Gaia BH and its tertiary star is wide, these
systems are expected to be observed as resolved sources by Gaia
\citep{2021MNRAS.506.2269E, 2022ApJ...926....1T}.

In this paper, we report the discovery of tertiary-star candidates
around Gaia BHs. We also compare them with Gaia BH-like systems formed
in star cluster simulations and discuss the formation scenario of Gaia
BHs in star clusters. The remainder of this paper is organized as
follows. In Section~\ref{sec:Tertiary}, we describe our method for
identifying tertiary-star candidates of Gaia BHs. In
Section~\ref{sec:Simulation}, we present the properties of Gaia BHs
with and without tertiary stars in numerical simulations. In
Section~\ref{sec:Discussion}, we compare observed Gaia BHs that have
tertiary stars with simulated counterparts. In
Section~\ref{sec:Summary}, we summarize our findings.

\section{Teriary star candidates}
\label{sec:Tertiary}

We search for tertiary companions to Gaia BHs in the Gaia archive
as follows. First, we select stars within a projected separation of
1 pc from each Gaia BH. The parallaxes of each star and Gaia BH pair
are required to agree within $3\sigma$:
\begin{eqnarray}
  |\varpi_{3}-\varpi_{\rm GBH}| < 3
  \sqrt{\sigma_{\varpi_{3}}^2+\sigma_{\varpi_{\rm GBH}}^2},
\end{eqnarray}
where $\varpi_{3}$ and $\varpi_{\rm GBH}$ are the parallaxes of the
star and Gaia BH, and $\sigma_{\varpi_{3}}$ and $\sigma_{\varpi_{\rm
    GBH}}$ are their standard errors. These two selection criteria
follow \cite{2021MNRAS.506.2269E}. We then compute the orbital energy
of each pair:
\begin{eqnarray}
  E_{\rm orb} = \frac{1}{2} \frac{m_{3}m_{\rm GBH}}{m_{3}+m_{\rm
      GBH}} |\vec{v}_{3,\perp}-\vec{v}_{\rm GBH,\perp}|^2 -
  \frac{Gm_{3}m_{\rm GBH}}{r_{\perp}},
\end{eqnarray}
where $m_3$ and $m_{\rm GBH}$ are the masses of the star and the Gaia
BH, $\vec{v}_{3,\perp}$ and $\vec{v}_{{\rm GBH},\perp}$ are their
tangential velocities, and $r_{\perp}$ is their projected
separation. Here, we use the nominal values for $\vec{v}_{3,\perp}$,
$\vec{v}_{{\rm GBH},\perp}$, and $r_{\perp}$, assuming that each star
lies at the same distance as its paired Gaia BH. We adopt relatively
large masses of $m_3=1 \msun$ and $m_{\rm GBH}=50 \msun$ to avoid
missing potential candidates. 

\begin{figure*}[ht!]
  \includegraphics[width=0.32\linewidth]{\fdir/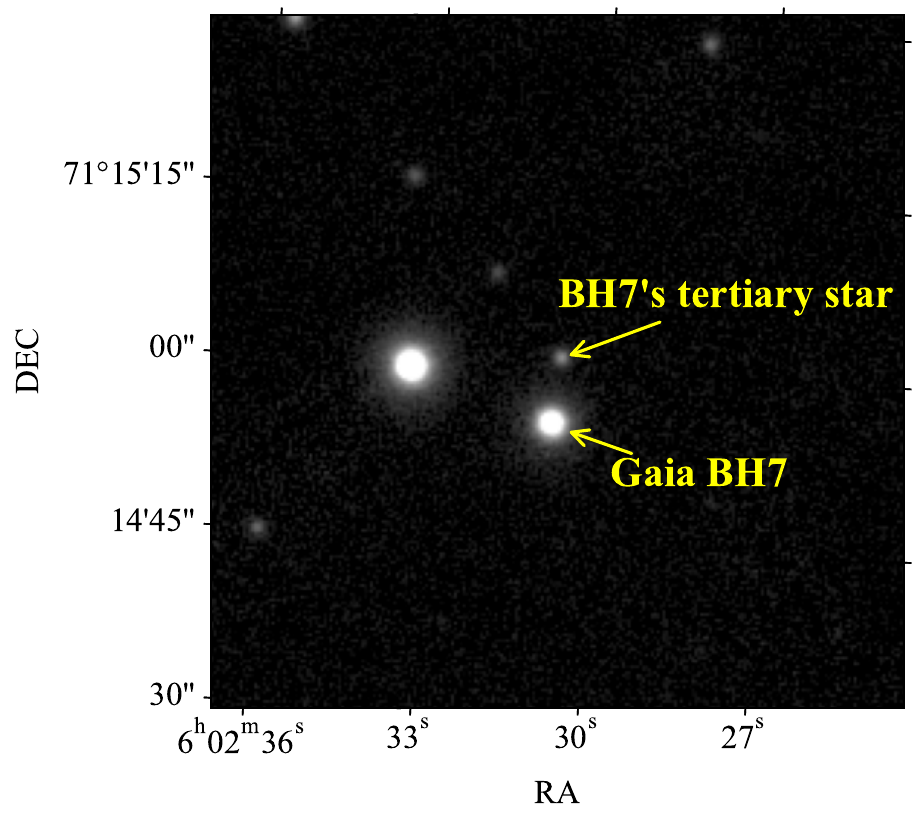}
  \includegraphics[width=0.32\linewidth]{\fdir/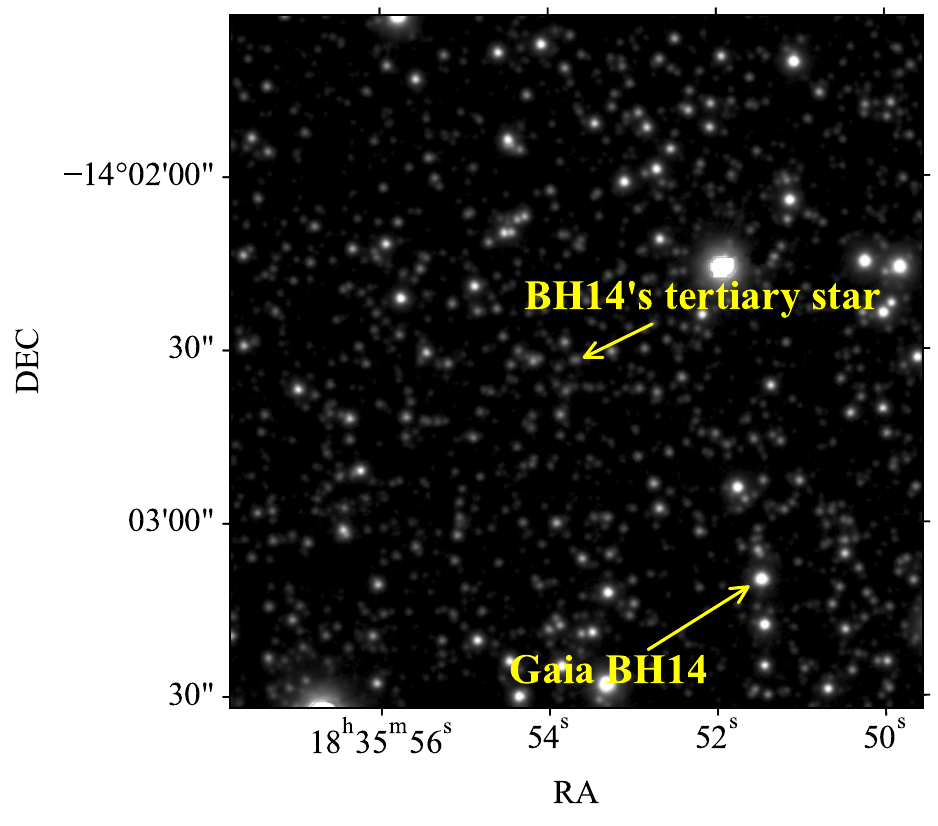}
  \includegraphics[width=0.32\linewidth]{\fdir/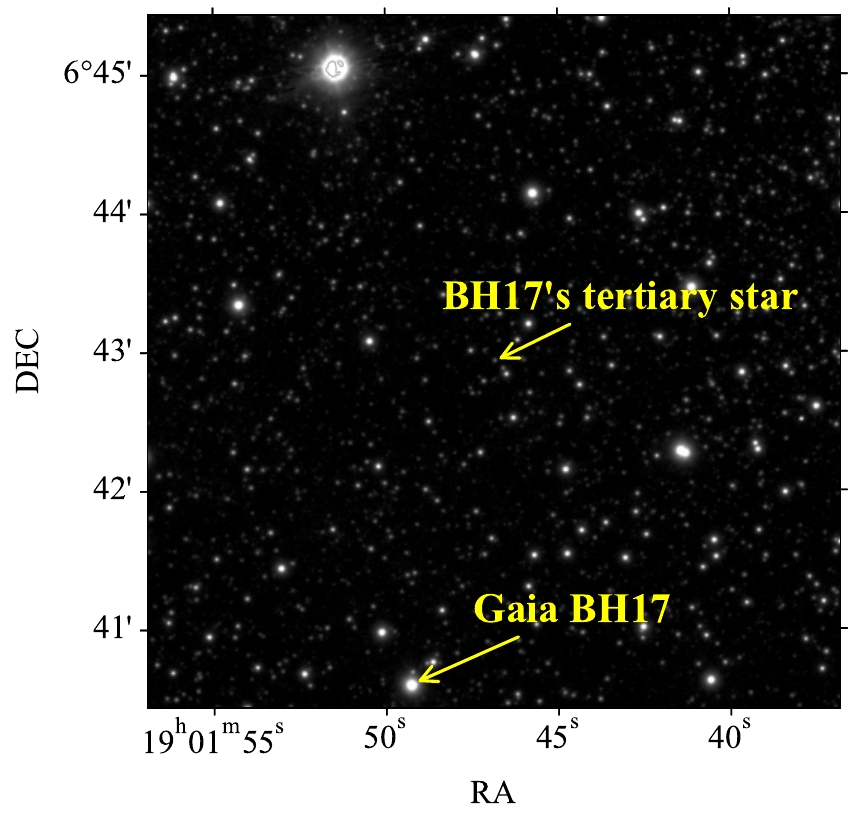}
   \caption{Pan-STARRS $z$-band image ($60$, $120$, and $225\arcsec$ on a side) centered on
the tertiary candidate of Gaia BH7, BH14, and BH17, respectively. \label{fig:panstarrs}}
\end{figure*}

We identify three pairs with negative orbital energy ($E_{\rm orb} <
0$), as summarized in Table \ref{tab:Summary}. Figure
\ref{fig:panstarrs} shows the relative positions of the components in
each pair.  Using Gaia DR4 field-star counts within \(2^\circ\) of
each candidate, we estimated the probability of a chance alignment at
least as close as observed in both sky position and proper motion. For
Gaia BH7, BH14, and BH17, the resulting Poisson probabilities are
\(0.0017\%\) (\(4.1\sigma\)), \(7.1\%\) (\(1.5\sigma\)), and \(9.7\%\)
(\(1.3\sigma\)), respectively. All three probabilities are relatively
low, with the particularly low probability for Gaia BH7 reflecting
both the candidate's small angular separation from the BH and the low
surface density of field stars in this region.

\begin{deluxetable*}{llcccccccc}
\tabletypesize{\small}
\tablewidth{0pt}
\setlength{\tabcolsep}{3pt}
\tablecaption{Gaia DR4 astrometry and photometry of three BH systems and their tertiary candidates\label{tab:Summary}.}
\tablehead{
\colhead{Component} & \colhead{Gaia DR4 source ID} & \colhead{$\varpi$} & \colhead{$\mu_{\alpha}$} & \colhead{$\mu_\delta$} & \colhead{$G$} & \colhead{$\rm BP{-}RP$} & \colhead{$A_G$} & \colhead{$E_{\rm BP-RP}$} & \colhead{HRD} \\[-1mm]
\colhead{} & \colhead{} & \colhead{(mas)} & \colhead{(mas\,yr$^{-1}$)} & \colhead{(mas\,yr$^{-1}$)} & \colhead{(mag)} & \colhead{(mag)} & \colhead{(mag)} & \colhead{(mag)} & \colhead{verdict}
}
\startdata
Gaia BH7 & 1107730481491145216 & $0.415{\pm}0.021$ & $-0.011{\pm}0.025$ & $3.084{\pm}0.018$ & $15.36$ & $0.84$ & $0.57$ & $0.29$ &  \\
Tertiary & 1107730515848486016 & $0.861{\pm}0.201$ & $-0.079{\pm}0.070$ & $2.995{\pm}0.092$ & $19.60$ & $1.78$ & $0.09$ & $0.05$ & $\checkmark$ \\
\hline
Gaia BH14 & 4103755493819511168 & $0.502{\pm}0.019$ & $0.663{\pm}0.018$ & $-0.543{\pm}0.012$ & $14.29$ & $0.92$ & $1.59$ & $0.80$ &  \\
Tertiary & 4103755523781172352 & $0.834{\pm}0.177$ & $0.655{\pm}0.106$ & $-0.612{\pm}0.088$ & $18.72$ & $1.75$ & $1.28$ & $0.65$ & $\checkmark$ \\
\hline
Gaia BH17 & 4306674419080509312 & $1.232{\pm}0.010$ & $2.151{\pm}0.005$ & $-1.500{\pm}0.004$ & $12.57$ & $0.94$ & $1.55$ & $0.79$ &  \\
Tertiary & 4306677782039966720 & $-0.402{\pm}0.707$ & $2.030{\pm}0.315$ & $-1.611{\pm}0.264$ & $20.51$ & $4.01$ & \nodata & \nodata & $\times$ \\
\enddata
\tablecomments{Quoted errors are catalog $1\sigma$ uncertainties. Extinction and reddening refer to the individual source and come from GSP-Phot \citep{2026arXiv261204802C}. Ellipses indicate unavailable measurements. The BH17 candidate has a BP flux-to-error ratio of only 1.7, corresponding to a $1\sigma$ uncertainty of about 0.5 mag on the bright side and 1 mag on the faint side. The HRD verdict is explained in Figure \ref{fig:hrdiagram} and the main text. }
\end{deluxetable*}


We can see that each pair of a Gaia BH and a tertiary candidate has
different nominal parallaxes.  However, the Gaia parallaxes of these
tertiary stars can be considered unreliable. These tertiary stars are
faint, with apparent magnitudes fainter than $18\text{ mag}$ in the G
band. The parallax-over-error ratios exceed $20$ for the Gaia BHs,
whereas they fall below $5$ for their tertiary stars. In addition, the
formal parallax uncertainties in Gaia DR4 have been reported to be
generally underestimated by a factor of 1.05--1.3
\citep{2026arXiv261203167H}, which, if accounted for, would further
weaken the evidence that the Gaia BHs and their respective tertiary
candidates lie at different distances.

\begin{figure}[ht!]
  \plotone{\fdir/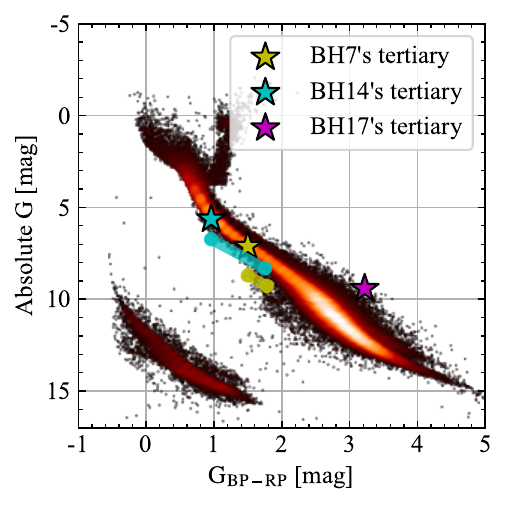}
  \caption{Hertzsprung--Russell diagram (HRD) of the tertiary star
    candidates around Gaia BH7, BH14, and BH17, together with stars
    selected using the same criteria as in Figure 6(c) of
    \citet{2018A&A...616A..10G}.  Each star symbol indicates the
    $G$-band absolute magnitude and $\text{BP}-\text{RP}$ color of a
    tertiary candidate when adopting the parallax, extinction, and
    reddening of its paired Gaia BH. Each pair of filled circles
    connected by a line shows the $G$-band absolute magnitude and
    $\text{BP}-\text{RP}$ color of a tertiary candidate when adopting
    its own parallax. Extinction and reddening are omitted for the
    lower-right points, whereas the extinction and reddening of the
    Gaia BH are applied to the upper-left points.
    \label{fig:hrdiagram}}
\end{figure}

We test whether it is more plausible for a tertiary candidate to share
the same parallax as its paired Gaia BH. In this case, we assume that
the parallax and extinction of the Gaia BH are accurate. Figure
\ref{fig:hrdiagram} shows the positions of the tertiary candidates on
the Hertzsprung--Russell diagram (HRD) when adopting the parallaxes of
the Gaia BHs and those of the tertiary candidates themselves. Each
star symbol indicates the $G$-band absolute magnitude and
$\text{BP}-\text{RP}$ color of a tertiary candidate when adopting the
parallax, extinction, and reddening of its paired Gaia BH. By
contrast, each pair of filled circles connected by a line shows the
$G$-band absolute magnitude and $\text{BP}-\text{RP}$ color of a
tertiary candidate when adopting its own parallax. Extinction and
reddening are omitted for the lower-right circles, whereas the
extinction and reddening of the Gaia BH are applied to the upper-left
circles. Because these stars have larger parallaxes (i.e., lie closer
to us) than their paired Gaia BHs and should experience lower
extinction and reddening, their true intrinsic positions should lie
between these two circles if their own parallaxes are accurate. Note
that the tertiary candidate of Gaia BH17 lacks such a pair of filled
circles because its measured parallax is negative.

While the tertiary candidates of Gaia BH7 and Gaia BH14 lie off
the main sequence when their own parallaxes are adopted, they fall
onto the main sequence when the parallaxes of their corresponding
Gaia BHs are adopted. By contrast, the tertiary candidate of Gaia
BH17 still lies off the main sequence even when the parallax of Gaia
BH17 is adopted. From this, we conclude that the first two
candidates likely lie at the same distances as their paired Gaia
BHs, whereas the third is a chance alignment. If we assume that the
tertiary candidates of Gaia BH7 and Gaia BH14 share the parallaxes
of their paired Gaia BHs, their $G$-band absolute magnitudes are
$7.11$ and $5.63\text{ mag}$, respectively. This implies that they
are K/M dwarfs with masses of $\sim 0.7$ and $\sim 0.8\msun$,
respectively, according to PARSEC version 1.2S
\citep{2014MNRAS.445.4287T}. These values are summarized in Table
\ref{tab:MCTest}.

\begin{figure}[ht!]
  \plotone{\fdir/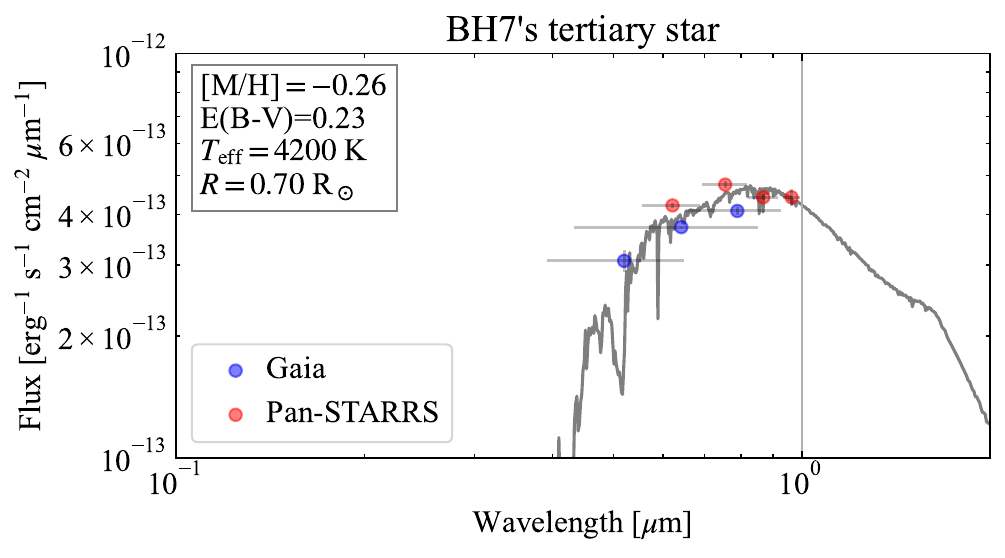}
  \caption{Spectral energy distribution (SED) of the tertiary star of Gaia
BH7. The SED comprises Gaia $G$, $\text{BP}$, and $\text{RP}$
photometry together with Pan-STARRS $r$, $i$, $z$, and $y$
photometry. We synthesize the best-fit spectrum using the {\tt
  pystellibs} code with the BaSeL library, adopting the parallax of
Gaia BH7. \label{fig:constructSed}}
\end{figure}

We show the spectral energy distribution (SED) of Gaia BH7's tertiary
star in Figure \ref{fig:constructSed} and synthesize the best-fit
spectrum using the {\tt pystellibs}
code\footnote{\url{https://github.com/mfouesneau/pystellibs}} with the
BaSeL library \citep{1997A&AS..125..229L, 1998A&AS..130...65L}. In the
fit, we adopt the parallax of Gaia BH7 and fix the metallicity and
reddening parameters ($[\text{M/H}]$ and $E(B-V)$, respectively) to
those of Gaia BH7. The resulting effective temperature ($T_{\rm eff}$)
and stellar radius ($R$) are $4200\text{ K}$ and $0.70\rsun$,
respectively, which is consistent with the stellar mass of $\sim
0.7\msun$ noted above.  The SED of the tertiary candidate around Gaia
BH14 is difficult to constrain because photometry from other surveys
blends the candidate with a neighboring star of comparable brightness
just 0.67 arcsec away.

\begin{deluxetable*}{lcccccc}
\tablewidth{0pt}
\tablewidth{0pt} \tablecaption{Stellar parameters required to
  investigate whether a Gaia BH and a tertiary candidate are
  gravitationally bound, and the results of those investigations.
  \label{tab:MCTest}}
\tablehead{
  \colhead{Name} & $m_{\rm GBH}$ & $M_{\rm G,3}$ & $m_{3}$ & $d_{\rm proj}$ & $P$ & Boundness \\
& [$\msun$] & [mag] & [$\msun$] & [$10^4$ au] & [\%] & Verdict
}
\startdata
BH7  & $15.41$ & $7.11$ & $0.7$ & $1$  & $41$ & $\checkmark$ \\
BH14 & $11.77$ & $5.63$ & $0.8$ & $10$ & $7$  & $\times$ \\
BH17 & $10.00$ & $9.41$ & $0.1$ & $10$ & $6$  & $\times$
\enddata

\tablecomments{$m_{\rm GBH}$ is the total mass of Gaia BH, the sum of
  BH and its companion masses. $d_{\rm proj}$ is the projected
  distance between Gaia BH and its tertiary candidate. $P$ is the
  probability that Gaia BH and its tertiary candidate have a negative
  orbital energy.}

\end{deluxetable*}

Thus far, we have only estimated the orbital energies between Gaia BHs
and their tertiary candidates using nominal astrometric values. Here,
we calculate the orbital energies ($E_{\rm orb}$) of hypothetical
triple systems involving Gaia BH7 and Gaia BH14 while accounting for
the astrometric uncertainties of both the Gaia BHs and their tertiary
candidates. First, we fix the masses of the Gaia BH and the tertiary
companion (see Table \ref{tab:MCTest}). For each Gaia BH and its
tertiary candidate, we randomly generate $10^3$ and $10^6$ Monte Carlo
realizations, respectively, of right ascension, declination, parallax,
proper motion in right ascension, and proper motion in declination
using their respective astrometric covariance matrices. For each
tertiary candidate, we retain realizations whose parallaxes agree with
that of the paired Gaia BH within $1\sigma$, which reduces the sample
sizes to $\sim 7000$ and $\sim 10000$ for the tertiary candidates of
Gaia BH7 and Gaia BH14. Finally, for each of the $10^3$ Gaia BH
realizations, we randomly draw one realization from the filtered
tertiary sample and compute their orbital energy. As summarized in
Table \ref{tab:MCTest}, we find that $41$ and $7$ \% of the resulting
pairs have negative orbital energy for Gaia BH7 and Gaia BH14,
respectively.

We also perform the same test for Gaia BH17, which was already ruled
out by the HRD check. We set the tertiary mass to $0.1$ and $1.0\msun$
in order to compare the bound probability with those of Gaia BH7 and
Gaia BH14. We find bound probabilities of $\sim 6$ \% in both cases,
which is comparable to that of Gaia BH14. This indicates that even
when a Gaia BH and a tertiary candidate are not gravitationally bound,
they can appear bound with a probability at this level. Moreover, Gaia
BH14 lies in a crowded region (or on the Galactic plane), making a
chance alignment likely, as seen in Figure \ref{fig:panstarrs}.
Because a bound fraction of this magnitude can arise even for unbound
pairs, we generally do not treat Gaia BH14 as a reliable candidate,
though we retain it in our candidate list as a precaution.

Ultimately, we regard the Gaia BH7 system as a
promising candidate, whereas we consider Gaia BH14 less promising
while retaining it as a precaution.

\section{Tertiary stars in simulations}
\label{sec:Simulation}

We search for Gaia BH-like binaries in gravitational $N$-body
simulations of star clusters and investigate whether these binaries
have luminous tertiary companions. We now introduce our $N$-body
simulations, which follow the setup of \cite{2024OJAp....7E..39T}. We
use the $N$-body code PeTar \citep{2020MNRAS.497..536W}, and the
initial conditions of the star clusters are summarized in
Table~\ref{tab:Starcluster}. In the fiducial model, each cluster's
initial mass ($M_{\rm cl}$) and half-mass density ($\rho_{\rm cl}$)
are $1000\msun$ and $20\msun$/pc$^3$, respectively, with a
metallicity of $Z=0.02$. Initially, the binary fraction
($f_{\rm b,<5\msun}$) is $0.2$ for primary masses below $5\msun$. Each
cluster orbits in the Milky Way disk at a Galactocentric distance of
8 kpc. We vary $M_{\rm cl}$, $Z$, $\rho_{\rm cl}$, and
$f_{\rm b,<5\msun}$ as listed in Table~\ref{tab:Starcluster}; these
parameters are consistent with those of open clusters in the Milky
Way and nearby galaxies \citep{2010ARA&A..48..431P,
  2019ARA&A..57..227K}. Each model has a total cluster mass of
$10^7 \msun$, corresponding to a combined total mass of
$1.2 \times 10^8 \msun$ across all models. We adopt low-mass star
clusters ($200$ -- $2000\msun$) because most Gaia BHs orbit in the
Milky Way disk. We evolve the clusters for 1 Gyr and find that they
are tidally disrupted before 1 Gyr.

{
  \setlength{\tabcolsep}{1pt}
\begin{deluxetable}{lcccccc}
\tablewidth{0pt}
\tablecaption{Summary of the star cluster simulations and their
  results. \label{tab:Starcluster}}
\tablehead{
  \colhead{Model} & $M_{\rm cl}$ & $Z$ & $\rho_{\rm cl}$ & $f_{{\rm b},<5\msun}$ & $N_{\rm GBH}$ & $f_{\rm 3}$ \\
  & [$\msun$] & & [$\msun$/pc$^3$] & & &
}
\startdata
Fiducial & 1000 & 0.02 & 20 & 0.2 & 73 & 0.12 \\
$M=200\msun$ & 200 & 0.02 & 20 & 0.2 & 18 & 0.28 \\
$M=500\msun$ & 500 & 0.02 & 20 & 0.2 & 23 & 0.13 \\
$M=2000\msun$ & 2000 & 0.02 & 20 & 0.2 & 122 & 0.16 \\
$Z=0.01$ & 1000 & 0.01 & 20 & 0.2 & 81 & 0.22 \\
$Z=0.005$ & 1000 & 0.005 & 20 & 0.2 & 102 & 0.21 \\
$Z=0.002$ & 1000 & 0.002 & 20 & 0.2 & 109 & 0.32 \\
$Z=0.0002$ & 1000 & 0.0002 & 20 & 0.2 & 78 & 0.24 \\
$\rho=2$ & 1000 & 0.02 & 2 & 0.2 & 21 & 0.10 \\
$\rho=200$ & 1000 & 0.02 & 200 & 0.2 & 104 & 0.26 \\
$f_{{\rm b},<5\msun}=0.0$ & 1000 & 0.02 & 20 & 0.0 & 14 & 0.07 \\
$f_{{\rm b},<5\msun}=0.5$ & 1000 & 0.02 & 20 & 0.5 & 103 & 0.21 \\
\enddata
\tablecomments{$M_{\rm cl}$, $\rho_{\rm cl}$, and $f_{{\rm
      b},<5\msun}$ are the initial cluster mass, initial half-mass
  density, and initial binary fraction for primary masses below $5
  \msun$, respectively. $Z$ is the cluster metallicity. $N_{\rm GBH}$
  is the number of Gaia BH-like binaries, and $f_3$ is the fraction of
  Gaia BH-like binaries with tertiary companions. Each model simulates
  a large ensemble of star clusters with a total mass of $10^7\msun$,
  corresponding to a combined total mass of $1.2 \times 10^8\msun$
  across all models.}
\end{deluxetable}
}

We define Gaia BH-like binaries as follows. They have orbital periods
between $10^2$ and $10^4$ days and orbital eccentricities between
$0$ and $1$. The BH companions are main-sequence or red-giant stars
with masses of $0.7$ -- $2.1\msun$. Not imposing a constraint on the
orbital eccentricity may seem unusual because most Gaia BHs have
non-zero eccentricities. However, this is not an issue because our
Gaia BH-like binaries form exclusively through dynamical capture.
These parameter ranges match those of most Gaia BHs: only 5 of the 26
Gaia BHs fall outside them, namely Gaia BH4, BH6, BH10, BH17, and
BH21. Gaia BH4 and BH17 have orbital periods of $\sim 2$ and $\sim
20$ days, the luminous companions of Gaia BH6 and BH10 are hot
subdwarfs, and the companion of Gaia BH21 is a white dwarf. These
systems may form through standard binary evolution models
\citep{2026arXiv261211142X, 2026arXiv261211420S}. For the same
reasons, we exclude the BH binaries with OB-type companions reported
by \cite{2026arXiv261213669J}.

We define a tertiary star of a Gaia BH-like binary as follows. A
tertiary star is gravitationally bound to a Gaia BH-like binary and is
a main-sequence or red-giant star. We impose no constraint on the
mass of the tertiary star. Occasionally, a binary is gravitationally
bound to a Gaia BH-like binary; if at least one component of that
binary is a main-sequence or red-giant star, we also classify it as a
tertiary star of the Gaia BH-like binary, just as when the tertiary
component is a single star.

\begin{figure*}[ht!]
  \plotone{\fdir/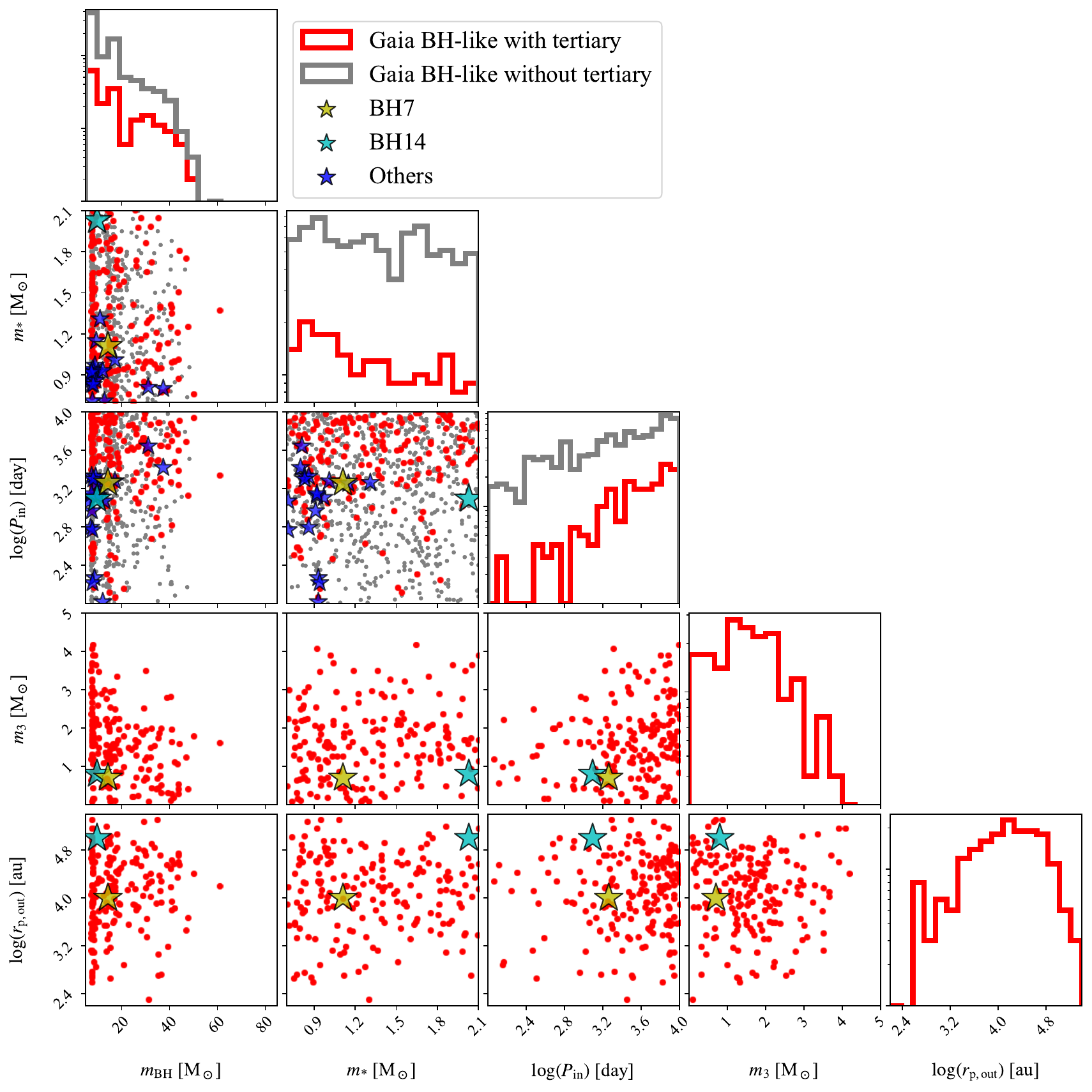}
  \caption{Parameter distributions of Gaia BH-like binaries with and
    without tertiary stars. The plotted parameters are BH mass
    ($m_{\rm BH}$), BH companion mass ($m_*$), orbital period of the
    Gaia BH-like binary ($P_{\rm in}$), tertiary mass ($m_3$), and
    apocenter distance of the outer binary ($r_{\rm p,out}$). When a
    tertiary is a binary consisting of two main-sequence or red-giant
    stars, $m_3$ is defined as their total mass. When a tertiary is a
    binary consisting of one compact object and one main-sequence or
    red-giant star, $m_3$ is defined solely as the mass of the
    main-sequence or red-giant star. The vertical axes of the
    histograms are on a logarithmic scale. Star symbols indicate the
    parameters of observed Gaia BHs, excluding BH4, BH6, BH10, BH17,
    and BH21. For Gaia BH7 and BH14, projected separations to the
    tertiary stars are shown in place of the apocenter distances of
    the outer binaries. \label{fig:pickup_gaiabh}}
\end{figure*}

In Table \ref{tab:Starcluster}, we summarize the number of Gaia
BH-like binaries ($N_{\rm GBH}$) and the fraction of Gaia BH-like
binaries with a tertiary star ($f_3$) at 1 Gyr. For each individual
model, $N_{\rm GBH}$ ranges from $\sim 10$ to $\sim 100$, and $f_3$
lies between $0.1$ and $0.2$.  Across all models combined, $N_{\rm
  GBH}$ is $848$ and $f_3$ is $0.21$. We can therefore argue that
there is a statistically sufficient sample of Gaia BH-like binaries,
including those with tertiary stars.

Figure \ref{fig:pickup_gaiabh} shows the parameter distributions of
Gaia BH-like binaries with and without tertiary stars in our
simulations. None of $m_{\rm BH}$, $m_*$, or $P_{\rm in}$ shows a
strong correlation with whether a Gaia BH-like binary has a tertiary
star, although systems with longer $P_{\rm in}$ may be slightly more
likely to host one. The tertiary mass distribution peaks at $\sim
1\msun$ because Gaia BH-like binaries preferentially dynamically
capture stars that are both relatively abundant and relatively
massive, while a small fraction of tertiary components reach $m_3
\gtrsim 2\msun$ because they are binaries consisting of two
main-sequence or red-giant stars. The distribution of apocenter
distances for the outer binaries peaks at $\sim 10^4\text{ au}$,
where these wide orbits are only weakly perturbed by the inner Gaia
BH-like binaries and Galactic tides.

\section{Discussion}
\label{sec:Discussion}

We compare the tertiary companion of Gaia BH7 with those of simulated
Gaia BH-like binaries. Gaia BH7's tertiary star has a mass of $\sim
0.7\msun$, which is only slightly offset from the peak of the tertiary
mass distribution in simulated Gaia BH-like binaries ($\sim 1
\msun$). The projected separation between Gaia BH7 and its tertiary
star is $\sim 10^4$ au, matching the peak of the apocenter distance
distribution for outer binaries in simulated Gaia BH-like binaries
with tertiary stars. Overall, the properties of Gaia BH7 and its
tertiary star are consistent with those of simulated Gaia BH-like
binaries with tertiary companions.

Although Gaia BH14 is less likely than Gaia BH7 to host a tertiary
star, we also compare the tertiary companion of Gaia BH14 with
those of simulated Gaia BH-like binaries as a precaution. Gaia
BH14's tertiary star has a mass of $\sim 0.8 \msun$, which lies
closer to the peak of the tertiary mass distribution in simulated
Gaia BH-like binaries than that of Gaia BH7. The projected
separation between Gaia BH14 and its tertiary star is $\sim 10^5$
au. Although this separation has a low statistical probability with
respect to the apocenter distance distribution, it remains
plausible. Overall, the Gaia BH14 system with its tertiary star
resembles simulated Gaia BH-like binaries that have tertiary
companions.

As summarized in Table \ref{tab:Starcluster}, simulated Gaia BH-like
binaries have tertiary stars with a probability of $10$ -- $20$
\%. Figure \ref{fig:pickup_gaiabh} shows that this probability does
not depend strongly on the parameters of the Gaia BH-like binaries
($m_{\rm BH}$, $m_*$, and $P_{\rm in}$). Across the parameter range
of interest, Gaia BHs are therefore expected to host a tertiary star
with a $10$ -- $20$ \% probability. There are $21$ such Gaia BHs
in our sample. On the other hand, there is one observed Gaia BH
likely to have a tertiary star (Gaia BH7), or two if we include a
less likely candidate (Gaia BH14). If only Gaia BH7 truly has a
tertiary star, the observed fraction is $\sim 5$ \%, which is
slightly lower than the simulated values. However, if Gaia BH14
also has one, the fraction increases to $\sim 10$ \%, which is
consistent with the simulations. At present, this tension is
unlikely to rule out the star cluster formation scenario for Gaia
BHs.

Currently, what hinders further progress in this discussion is the low
astrometric precision of the tertiary star due to its faintness. This
precision may improve with a longer astrometric baseline in Gaia DR5
\citep{2016A&A...595A...1G, 2026arXiv261206191G}. It may also be
improved by combining astrometry with that from other telescopes, such
as the Nancy Grace Roman Space Telescope \citep{2019arXiv190205569A}.

\section{Summary}
\label{sec:Summary}

We search for tertiary companions to Gaia BHs and find a promising
tertiary candidate around Gaia BH7 with a Gaia source ID of
1107730515848486016. Our HRD and SED analyses indicate that the
heliocentric distance of this tertiary candidate matches that of Gaia
BH7. Based on their positions and proper motions, the tertiary
candidate is gravitationally bound to Gaia BH7 with a high
probability ($\sim 40$ \%).

Gaia BH14 may have a tertiary companion with a Gaia source ID of
4103755523781172352. Although their heliocentric distances may be
consistent, the probability that they are gravitationally bound is low
($\lesssim 10$ \%). Moreover, because Gaia BH14 lies in a crowded
region (or on the Galactic plane), the tertiary candidate and Gaia
BH14 may be aligned by chance along the line of sight. Nevertheless,
we retain this system in our candidate list of Gaia BHs with tertiary
stars.

These Gaia BHs with tertiary candidates match the simulated Gaia BHs
that host tertiary stars. Although the observed fraction of Gaia BHs
with tertiary stars ($5$ -- $10$ \%) is slightly lower than that in
our numerical simulations ($10$ -- $20$ \%), the two remain
consistent within current uncertainties. Therefore, the star cluster
formation scenario for Gaia BHs remains viable. This discussion will
become more robust once the astrometry of tertiary stars improves in
Gaia DR5 or with follow-up observations from facilities such as the
Nancy Grace Roman Space Telescope.

\begin{acknowledgments}
  This research is supported partly by Grants-in-Aid for Scientific
  Research, 24K07040, 25K01035 (A.T.), and 26KJ0211 (T.T.) . A.T. also
  thanks the Step-up program at Fukui Prefectural University.

  We acknowledge the Gaia data provided by ESA and processed by the
  Gaia Data Processing and Analysis Consortium (DPAC)
  \citep{2016A&A...595A...1G, 2026arXiv261206191G}. National
  institutions fund DPAC, notably those participating in the Gaia
  Multilateral Agreement.

  The Pan-STARRS1 Surveys (PS1) and the PS1 public science archive
  have been made possible through contributions by the Institute for
  Astronomy, the University of Hawaii, the Pan-STARRS Project Office,
  the Max-Planck Society and its participating institutes, the Max
  Planck Institute for Astronomy, Heidelberg and the Max Planck
  Institute for Extraterrestrial Physics, Garching, The Johns Hopkins
  University, Durham University, the University of Edinburgh, the
  Queen's University Belfast, the Harvard-Smithsonian Center for
  Astrophysics, the Las Cumbres Observatory Global Telescope Network
  Incorporated, the National Central University of Taiwan, the Space
  Telescope Science Institute, the National Aeronautics and Space
  Administration under Grant No. NNX08AR22G issued through the
  Planetary Science Division of the NASA Science Mission Directorate,
  the National Science Foundation Grant No. AST-1238877, the
  University of Maryland, Eotvos Lorand University (ELTE), the Los
  Alamos National Laboratory, and the Gordon and Betty Moore
  Foundation.

  Numerical simulations are carried out on Small Parallel Computers at
  Center for Computa- tional Astrophysics, National Astronomical
  Observatory of Japan, the Yukawa Institute Computer Facility, and
  Cygnus/Pegasus at the CCS, University of Tsukuba.

  During the preparation of this work, the author used Gemini and
  ChatGPT to check grammar and improve readability.

\end{acknowledgments}

\begin{contribution}
  A. Tanikawa analyzed the data, performed the numerical
  simulations, created the figures, and led the writing of the
  manuscript. T. Tokuno analyzed the data, created the figure, and
  contributed to writing the manuscript. All authors participated in the scientific discussion and reviewed and edited the manuscript.
\end{contribution}


\end{CJK*}
\end{document}